\documentclass[preprint,12pt,numbers]{elsarticle}
\usepackage[T1]{fontenc}
\usepackage{lmodern,microtype,amsmath,amssymb,amsthm,booktabs,tabularx,array,graphicx,enumitem,hyperref}
\usepackage[margin=1in]{geometry}
\hypersetup{hidelinks}
\newtheorem{theorem}{Theorem}
\newtheorem{proposition}{Proposition}
\newtheorem{corollary}{Corollary}
\newcommand{\CT}{\textsc{Cross-Trace}}
\newcommand{\M}{\mathcal M}
\newcommand{\F}{\mathcal F}

\begin{document}
\journal{International Journal of Critical Infrastructure Protection}
\begin{frontmatter}
\title{CROSS-TRACE: Adversarially Robust Security Risk Certification for Critical Infrastructure via Decomposable Verification Frontiers}
\author[cs]{Halil Ibrahim Dursunoglu\corref{cor1}}
\ead{halilibrahim.dursunoglu@wmich.edu}
\author[cis]{Kaan Sulkalar}
\ead{kaan.sulkalar@wmich.edu}
\cortext[cor1]{Corresponding author}
\address[cs]{Department of Computer Science, Western Michigan University, Kalamazoo, Michigan, USA}
\address[cis]{Department of Computer Information Systems, Western Michigan University, Kalamazoo, Michigan, USA}
\begin{abstract}
Critical infrastructure operators may need to combine alarms from industrial process and network monitors without knowing whether their records refer to the same events. Individual alarm rates alone cannot determine their combined false-alarm risk. Resolving every correspondence is expensive, and even a verification reply can be wrong. We develop CROSS-TRACE, a deterministic risk-certification framework for a known benign population with uncertain one-to-one event correspondence and a global bound on incorrect verification replies. The framework decomposes admissible matchings into components, computes exact or Lagrangian-relaxed local risk frontiers, and combines them without duplicating the error budget. We prove soundness, exactness at minimum mismatch, dominance over a compatible monolithic relaxation, and a residual-distance criterion for robust verification. A bounded multi-step policy addresses the initial information plateau induced by erroneous replies. Across 119 matched synthetic scenarios, this policy resolves 111, compared with 112 for single-step contraction and 111 for equivalence-class edge cutting. On 40 genuinely decision-ambiguous laboratory TCP scenarios, it resolves 29, compared with 35 for edge cutting and 36 for Bayesian decision entropy. Controlled replay of synchronized industrial telemetry and graphs with up to 10,000 records per source further exposes the benefits and limits of decomposition. No incorrect conclusive decision is observed under the tested assumptions. The contribution is a verification-aware certificate and its structural guarantees, rather than a universally superior query policy or validated production intrusion detector.
\end{abstract}
\end{frontmatter}

\section{Introduction}
Consider an industrial control environment in which operators want to enable the union of two alerting systems, but only if their combined false-alarm rate is below an agreed limit. Redundant monitoring can improve visibility across process and network layers, yet unnecessary alarms can consume scarce operator attention and complicate escalation during normal operation. Each system can report the number of alarms it raised during a benign evaluation window. The team cannot necessarily determine which alerts refer to the same events: clocks differ, identifiers are incomplete, or logging systems report observations at different points in an application. Counting alarms separately does not resolve the decision. When their errors coincide, the union may produce relatively few false alarms; when they occur on different events, it may produce substantially more. A high-confidence match returned by a linkage model is not equivalent to a verified correspondence.

There are two questions here. The first is statistical or computational: what correspondence is plausible given the available evidence? The second is a decision question: do all correspondences still consistent with the evidence put the combined false-alarm rate on the same side of the operational limit? It is the second question that motivates this work. A team need not recover a complete event mapping if it can establish that the choice of mapping cannot change its decision. Conversely, a precise estimate from a likely mapping is insufficient if another admissible mapping reverses the conclusion.

The difficulty increases when verification is imperfect. An analyst might consult an archived request identifier, a flow record, or an endpoint log to check a candidate link. Some replies may be incorrect because the evidence is incomplete or compromised. We model this conservatively with a known upper bound on the total number of wrong binary replies. The bound is a declared assumption, not a quantity learned by the procedure. The central question is how to combine global matching constraints and this shared error budget into a risk decision that remains valid even when the order of verification is selected using an imperfect predictive heuristic.

Our approach, \CT, separates the decision certificate from the query policy. The certificate reasons over all admissible matchings, using exact optimization where practical and outer bounds elsewhere. The query policy may choose a single link or a batch. Neither a probability assigned to a match nor the expected utility of a verification query is permitted to override the certificate. This separation makes it possible to use Bayesian and worst-case strategies within the same decision contract.

Existing work on uncertain data integration already computes extremal aggregate values over plausible matchings \cite{turkcapar,sadinle}. Query-guided data cleaning and decision-oriented active learning likewise avoid the need to resolve every latent variable \cite{drien,sintos,golovin,javdani}. The specific problem considered here is narrower: a finite benign population, a globally constrained correspondence, an aggregate union-alarm threshold, and a shared adversarial reply budget. We do not introduce a new matching decomposition, a new Lagrangian duality method, or a general noisy-query learning theorem. Instead, we study their interaction in this risk-verification problem.

The contributions are as follows.
\begin{enumerate}[leftmargin=*]
\item A transcript-conditioned risk contract and a necessary and sufficient residual-distance condition for a guaranteed fixed verification continuation. An implicit counterexample formulation supplies an exact small-instance reference, and a threshold-crossing alternating-cycle characterization identifies when even complete distinct-edge verification cannot guarantee a decision.
\item A decomposable risk-frontier certificate that preserves a single global reply-error budget. We establish sharpness when local frontiers are exact, exactness at minimum mismatch, and dominance over monolithic relaxation under a common multiplier condition.
\item A hybrid implementation with cached local frontiers and bounded multi-step verification. We characterize the initial corruption-budget plateau and show when combinations of queries can resolve a decision even though single-query worst-case contraction is zero.
\item An evaluation of the certification and planning mechanisms, using exhaustive checks, seven competing query policies, a small-instance minimax reference, synchronized industrial replay, and actual benign TCP transactions logged at both endpoints. We retain abstentions, negative comparisons, and irreducible-graph runtime limitations.
\end{enumerate}
The intended result is an auditable decision about the evaluated population, not an estimate of future attack detection accuracy or proof of independence between security systems. For infrastructure protection, such a decision could inform offline acceptance testing of a proposed alarm configuration before deployment. It does not establish availability, process safety, or continuity of operation by itself.

\section{Related work and research gap}
\subsection{Security event correlation and downstream risk}
Security log correlation has a broad literature spanning alert aggregation, event sequences, attack graphs and learned representations. Recent reviews by Chuah et al.\ \cite{chuah} and Shaukat et al.\ \cite{shaukat} describe correlation techniques and their use in identifying patterns or multi-stage attacks. Our setting starts after individual binary alarm decisions have been produced. We ask whether uncertainty about record identity can still change the combined benign alarm count. An attack graph or a high-scoring correlation can help construct a candidate set, but it cannot by itself certify that the true correspondence is included. This distinction prevents a claim about a downstream false-alarm bound from being mistaken for a claim about incident reconstruction.

\subsection{Record linkage and query-guided uncertainty resolution}
Sadinle's Bayesian treatment of bipartite matchings \cite{sadinle} illustrates why linkage hypotheses must respect joint assignment constraints rather than independent pair decisions. Turkcapar and Krishnan \cite{turkcapar} study uncertainty intervals for aggregate queries on integrated datasets, with graph-based optimization over possible matches. This is especially close to our extremal risk computation; the use of matching-constrained minima and maxima is not new in isolation. Their data-integration question differs from a transcript-conditioned threshold decision with a bounded number of erroneous link checks.

Drien et al.\ \cite{drien} develop query-guided resolution for uncertain databases, selecting oracle calls to reduce uncertainty in a downstream result. Sintos et al.\ \cite{sintos} consider selecting uncertain numeric inputs for fact checking. Together these works establish the broader idea of selectively resolving uncertainty rather than cleaning all data. We build on that idea but must preserve one-to-one correspondence and a shared mismatch constraint across every possible linkage. Treating uncertain pairs independently, or assigning each graph component its own full error budget, changes the admissible evidence space and can weaken a certificate.

\subsection{Noisy active learning and optimization}
Equivalence-class edge cutting (EC$^2$) \cite{golovin} and decision-region methods \cite{javdani} acquire evidence until the remaining hypotheses support a common decision. Noisy decision-tree research also addresses the cost of acquiring unreliable observations \cite{jia}. We use a deterministic bounded-error contract, not a probabilistic confidence threshold. A prior can guide the next query, but a conclusive output must be correct for all matchings consistent with the declared budget. Our EC$^2$ comparison uses a finite expanded hypothesis space adapted to this contract, rather than presenting the published method as a weak random or entropy baseline.

Classical matching decomposition \cite{dulmage} allows us to factor admissible matchings; budgeted matching \cite{berger} supplies precedent for relaxing a side constraint. Implicit hitting-set algorithms \cite{chandrasekaran} motivate the exact fixed-plan reference. The technical question is how these primitives can support verification-conditioned risk bounds that compose across matching components with a single error budget, and what they imply about useful and impossible verification. Table~\ref{tab:related} summarizes the nearest methodological overlaps. The table compares the stated focus of the cited works; it is not a claim that none of their techniques could be extended to our setting.
\begin{table}[htbp]\centering\small
\caption{Relationship to the closest methodological literature.}\label{tab:related}
\begin{tabularx}{\linewidth}{@{}p{.27\linewidth}XX@{}}\toprule
Work & Established contribution relevant here & Scope of the present study \\ \midrule
Sadinle \cite{sadinle}; Turkcapar and Krishnan \cite{turkcapar} & Joint matchings; extremal aggregate queries & Error-budget-conditioned aggregate threshold certificates \\
Drien et al.\ \cite{drien}; Sintos et al.\ \cite{sintos} & Query-guided uncertainty reduction & Globally consistent links and possibly incorrect binary replies \\
Golovin et al.\ \cite{golovin}; Javdani et al.\ \cite{javdani}; Jia et al.\ \cite{jia} & Decision-oriented or noisy active testing & Deterministic feasible-set stopping with explicit risk frontiers \\
Dulmage and Mendelsohn \cite{dulmage}; Berger et al.\ \cite{berger} & Matching decomposition and budgeted matching & Shared mismatch-budget composition of exact and relaxed frontiers \\
Chandrasekaran et al.\ \cite{chandrasekaran} & Implicit hitting sets & Residual-error multicover for opposing risk matchings \\
\bottomrule\end{tabularx}
\end{table}

\section{Risk model and verification contract}\label{sec:model}
\subsection{Population and correspondence}
Let $A=\{a_1,\ldots,a_n\}$ and $B=\{b_1,\ldots,b_n\}$ represent two views of the same finite set of known benign events. Let $\alpha_i,\beta_j\in\{0,1\}$ denote their fixed alarm indicators. A bipartite graph $G=(A,B,E)$ encodes all candidate correspondences; $\M(G)$ denotes its perfect matchings, represented by binary edge vectors. Thus
\begin{equation}
\M(G)=\left\{x\in\{0,1\}^{|E|}:\ \sum_{j:(i,j)\in E}x_{ij}=1\ \forall i,\quad\sum_{i:(i,j)\in E}x_{ij}=1\ \forall j\right\}.
\end{equation}
We assume that the true correspondence $x^\star\in\M(G)$. The graph may contain spurious links; it must not exclude a true one. For union alarms, define $w_{ij}=\alpha_i\lor\beta_j$, and
\begin{equation}\label{eq:risk}
R(x)=w^\top x,\qquad \mathrm{FPR}_{\cup}(x)=R(x)/n.
\end{equation}
An integer limit $k=\lfloor n\tau\rfloor$, for a declared fraction $\tau\in[0,1]$, separates acceptable ($R\leq k$) from unacceptable ($R\geq k+1$) risk. All computations below use integer risk counts. There is no assumption of independence between alarm indicators. For example, with $h_A$ and $h_B$ alarms, unrestricted matching gives the range $[\max(h_A,h_B),\min(n,h_A+h_B)]$ for $R$; the candidate graph can tighten it.

\subsection{Verification errors and decision semantics}
Each distinct edge $e$ has a positive cost $c_e$ and may be queried once. A transcript $T=\{(e,y_e):e\in S\}$ contains binary replies to queried edges $S\subseteq E$. They need not be statistically independent. An adversary or faulty evidence service may produce up to $b$ incorrect replies over the audit as a whole. Define
\begin{equation}
m_T(x)=\sum_{e\in S}|x_e-y_e|,\quad \F_T=\{x\in\M(G):m_T(x)\leq b\}.
\end{equation}
For a nonempty feasible set let $L^*(T)=\min_{x\in\F_T}R(x)$ and $U^*(T)=\max_{x\in\F_T}R(x)$. A certificate may use sound outer bounds $L\leq L^*\leq U^*\leq U$. The decision is
\begin{equation}\label{eq:decision}
D(T)=\begin{cases}
\textsc{Inconsistent},&\F_T=\varnothing,\\
\textsc{Certify},&U\leq k,\\
\textsc{Reject},&L>k,\\
\textsc{Abstain},&\text{otherwise}.
\end{cases}
\end{equation}
The last outcome requests more evidence or records an unresolved decision at the query limit. An exact interval crossing the threshold means that the available evidence is genuinely insufficient. A relaxed interval crossing it may instead reflect numerical or relaxation looseness. This distinction matters for the algorithm and experiments.

\begin{proposition}[Conditional soundness]\label{prop:sound}
If $x^\star\in\M(G)$ and at most $b$ replies are wrong, every conclusive decision in \eqref{eq:decision} made with sound bounds is correct for $R(x^\star)$. With exact bounds, if both risk classes remain feasible, no deterministic conclusive decision is sound for every admissible world.
\end{proposition}
\begin{proof}
The assumptions imply $x^\star\in\F_T$. The true risk therefore lies inside the outer interval. If the exact interval crosses $k$, its attaining matchings give two worlds with opposite decisions and the same allowed transcript. Choosing either decision would be incorrect in one of them.
\end{proof}
Inconsistency detects some violations of the modeling assumptions, but not all of them. For instance, a missing true edge may leave an incorrect matching that explains the transcript perfectly. The certificate is not a method of verifying its own assumptions.

\section{Exact limits of verification}\label{sec:limits}
\subsection{Residual-error separation}
Partition $\F_T$ into safe and unsafe matchings $\F_T^0$ and $\F_T^1$. For $x\in\F_T$, let $r_T(x)=b-m_T(x)$. A fixed continuation $Q\subseteq E\setminus S$ reveals an answer string on the selected edges. Different matchings can have different residual budgets even though they explain the same transcript.
\begin{theorem}[Residual separation]\label{thm:separation}
A fixed continuation $Q$ guarantees a correct conclusive decision for every admissible response string if and only if every $x\in\F_T^0$ and $z\in\F_T^1$ satisfies
\begin{equation}\label{eq:sep}
\sum_{e\in Q}|x_e-z_e|\geq r_T(x)+r_T(z)+1.
\end{equation}
\end{theorem}
\begin{proof}
Possible answer strings for a matching are the Hamming ball around its restriction to $Q$ with radius equal to its residual budget. The two balls intersect only if the center distance $d$ is at most the sum of radii, by the triangle inequality. If $d\leq r_T(x)+r_T(z)$, choose an integer $j$ with $\max(0,d-r_T(z))\leq j\leq\min(d,r_T(x))$. Starting from the restriction of $x$, change exactly $j$ of the $d$ disagreement coordinates towards $z$. The resulting string is in both balls, so it cannot determine which risk class is true. Conversely, when all opposing balls are disjoint, any admissible answer string is compatible with at least one matching and with only one risk class.
\end{proof}
The distance argument is classical. Its implication for this model is that a fixed $2b+1$ requirement can be unnecessarily conservative after verification has begun: the correct pairwise demand is transcript dependent.

\subsection{Exact minimum-cost continuation}
Using binary variables $v_e$ for membership in $Q$, the exact fixed-continuation problem is
\begin{equation}\label{eq:master}
\begin{aligned}
\min_v\ &\sum_{e\notin S}c_ev_e\\
\text{s.t. }&\sum_{e\notin S}|x_e-z_e|v_e\geq 2b-m_T(x)-m_T(z)+1\\
&\hspace{1cm}\forall(x,z)\in\F_T^0\times\F_T^1,\qquad v_e\in\{0,1\}.
\end{aligned}
\end{equation}
The rows form an implicit weighted multicover. A mixed-integer separation oracle searches for two feasible opposing perfect matchings that violate the current plan. For each selected edge $e$, introduce a binary variable $u_e$ with $u_e\geq x_e-z_e$, $u_e\geq z_e-x_e$, $u_e\leq x_e+z_e$, and $u_e\leq2-x_e-z_e$. Add the constraints $R(x)\leq k$, $R(z)\geq k+1$, $m_T(x),m_T(z)\leq b$, and
\begin{equation}
m_T(x)+m_T(z)+\sum_{e\in Q}u_e\leq 2b.
\end{equation}
If the oracle finds a pair, its violated row is added to \eqref{eq:master}. Otherwise the current plan is separating. The master optimum is a lower bound on the complete problem; a separating master optimum attains that bound and is globally optimal for the fixed-continuation objective. Each added row excludes the current master candidate, so exact row generation terminates after finitely many candidates. This is not a polynomial-time guarantee. The software uses numerical mixed-integer solvers; mathematical exactness here assumes the optimization subproblems are solved correctly.

\begin{corollary}[Replanning cost bound]
Suppose an initial guaranteed fixed continuation exists. If at each step an exact minimum-cost fixed continuation is computed and an edge from it is queried, the total incurred cost before resolution is at most the initial optimum, in the absence of an external query cap.
\end{corollary}
\begin{proof}
Write $C(T)$ for the current fixed-continuation optimum and let $Q$ be an attaining plan. After querying $e\in Q$, any admissible reply to $Q\setminus\{e\}$ at the new transcript is an admissible reply to $Q$ at the previous transcript. Hence $Q\setminus\{e\}$ remains separating. For the new transcript $T'$, $C(T')\leq C(T)-c_e$. Telescoping and positive costs give the bound. Distinct queries and feasibility of the remaining plan ensure termination.
\end{proof}
This reference is useful for small graphs. It is not the claim made for our scalable heuristic, which uses interval contraction and does not solve \eqref{eq:master} at each query.

\subsection{A structural obstruction}
\begin{theorem}[Threshold-crossing alternating cycles]\label{thm:cycles}
At the initial transcript, assume both risk classes are nonempty. Let $\ell_k$ be the minimum number of edges in an alternating cycle whose flip changes the risk class of some perfect matching in $G$. Then every admissible response can be resolved by complete distinct-edge verification if and only if $\ell_k>2b$. If $\ell_k\leq2b$, no adaptive distinct-edge policy can guarantee a correct conclusive decision for every admissible response.
\end{theorem}
\begin{proof}
The symmetric difference of two perfect matchings is a disjoint union of even alternating cycles. Given an opposing pair, flip those cycles one by one, moving from a safe matching to an unsafe one. All intermediate assignments are perfect matchings in $G$. At least one flip crosses the threshold and its cycle length is no greater than the pair's total Hamming distance. Conversely, a threshold-crossing cycle defines an opposing pair at precisely that distance. Thus the minimum opposing-pair distance equals $\ell_k$. Theorem~\ref{thm:separation} applied to all edges yields the stated criterion. If an opposing pair has distance at most $2b$, it admits a common full response string. Any adaptive policy sees the same responses in both worlds when querying that string, so a guaranteed conclusive decision is impossible. The same holds conditional on a randomized policy's seed.
\end{proof}
At a nonempty transcript, the corresponding impossibility condition uses the remaining edge distance and the sum of residual budgets in \eqref{eq:sep}, not simply the length of a cycle. Cycle flips need not preserve transcript feasibility. We do not claim an efficient algorithm for finding the shortest threshold-crossing cycle in an arbitrary graph.

\section{Decomposable verification frontiers}\label{sec:frontiers}
\subsection{Admissible matching components}
Choose a reference perfect matching $p$ mapping row $i$ to column $p(i)$. Contract each reference pair to a vertex and insert a directed arc $i\to p^{-1}(j)$ for every candidate edge $(i,j)$. Compute the strongly connected components $C_1,\ldots,C_s$ of the directed graph. This construction implements a classical matching decomposition \cite{dulmage}.
\begin{proposition}[Exact factorization]
Every perfect matching is a union of local perfect matchings within these components. No edge between components belongs to a perfect matching. Every internal arc belongs to at least one perfect matching.
\end{proposition}
\begin{proof}
A perfect matching induces a permutation of the contracted vertices. Each permutation cycle is a directed cycle and hence lies within a strongly connected component. Conversely, local permutations form a global permutation. Each internal arc lies on a directed cycle (or is a loop); flipping the reference assignment along that cycle and leaving the remainder unchanged produces a perfect matching containing the arc.
\end{proof}
The graph can therefore be weakly connected but decomposable in matching space. Let $T_i$ be the local transcript in component $i$. A positive reply on an inadmissible edge consumes one error for every matching, while a negative reply consumes none. Let $f$ count such positive replies and $B=b-f$ be the remaining shared cap. If $B<0$ the transcript is inconsistent. Although inadmissible edges cannot change risk directly, querying them may reveal error-budget consumption. Excluding them from ordinary candidate selection is a heuristic choice, not a theorem of adaptive optimality.

\subsection{Local frontiers}
For each component, with local matching space $\M_i$, define the exact at-most-budget frontiers
\begin{equation}\label{eq:local}
\begin{split}
\ell_i^*(q)&=\min_{x_i\in\M_i:\, m_{T_i}(x_i)\leq q} w_i^\top x_i,\\
u_i^*(q)&=\max_{x_i\in\M_i:\, m_{T_i}(x_i)\leq q} w_i^\top x_i,\qquad q=0,\ldots,b.
\end{split}
\end{equation}
An infeasible cap is represented separately rather than by a numerical risk bound. We use exact enumeration for components with at most seven row vertices. This cutoff is an implementation parameter. For larger components, write $m_{T_i}(x_i)=a_i+d_i^\top x_i$, where $a_i$ counts positive local replies, and $(d_i)_e=1-2y_e$ on queried edges and zero otherwise. A minimum-weight assignment gives the exact minimum possible mismatch $m_i^{\min}$. Thus feasibility at cap $q$ is determined exactly by $m_i^{\min}\leq q$.

For each nonnegative multiplier $\lambda$, the directional assignment value is
\begin{equation}
D_i(q,\lambda;w_i)=\min_{x_i\in\M_i}(w_i+\lambda d_i)^\top x_i+\lambda(a_i-q).
\end{equation}
For any matching feasible at cap $q$, this value is no greater than its risk. Given a finite multiplier set $\Lambda_i$, define
\begin{equation}\label{eq:relax}
\begin{aligned}
\ell_i(q)&=\max\{0,\max_{\lambda\in\Lambda_i}D_i(q,\lambda;w_i)\},\\
u_i(q)&=\min\{n_i,-\max_{\lambda\in\Lambda_i}D_i(q,\lambda;-w_i)\},
\end{aligned}
\end{equation}
where $n_i$ is the number of records on either side of component $i$. These are outer bounds for feasible caps. A single assignment calculation per direction and multiplier serves every local cap, because the only cap-dependent term is $-\lambda q$. Relaxed optimizing matchings need not satisfy the cap; they are useful query candidates but not independently sufficient decision witnesses.

\begin{theorem}[Exactness at minimum mismatch]\label{thm:minmis}
If $n_i+1\in\Lambda_i$, the relaxed frontier is exact at $q=m_i^{\min}$. In particular, all feasible zero-error frontiers are exact.
\end{theorem}
\begin{proof}
The integer risk count varies over an interval of length at most $n_i$. A matching with mismatch count greater than $m_i^{\min}$ pays at least $n_i+1$ extra penalty at $\lambda=n_i+1$, which cannot be offset by any improvement in risk. Therefore the penalized optimum first minimizes mismatch and then risk. At $q=m_i^{\min}$ the penalty of such a matching vanishes, so the lower bound equals the exact minimum. Applying the argument to $-w_i$ gives the maximum. Other multipliers cannot improve a sound bound beyond the exact optimum.
\end{proof}

\subsection{One global budget: min--max convolution}
A local error cap is not an independent allowance. The caps must be allocated across components subject to their total being no greater than $B$. Define identity frontiers $\ell^{(0)}(q)=u^{(0)}(q)=0$ and for $i=1,\ldots,s$ compute
\begin{equation}\label{eq:dp}
\begin{aligned}
\ell^{(i)}(q)&=\min_{0\leq j\leq q}\{\ell^{(i-1)}(q-j)+\ell_i(j)\},\\
u^{(i)}(q)&=\max_{0\leq j\leq q}\{u^{(i-1)}(q-j)+u_i(j)\},
\end{aligned}
\end{equation}
excluding infeasible splits. The global interval is $I_T=[\ell^{(s)}(B),u^{(s)}(B)]$. Allocations totaling $B$ suffice because local caps are at-most caps. If there is no feasible split at $B$, the entire transcript is inconsistent.

\begin{theorem}[Shared-budget composition]\label{thm:composition}
If local bounds are sound and feasibility flags are exact, \eqref{eq:dp} detects transcript infeasibility exactly and produces sound global outer bounds. If every local frontier is exact, the global extrema are sharp. With $b=0$, the hybrid procedure gives exact bounds irrespective of component size.
\end{theorem}
\begin{proof}
A feasible global matching splits into local perfect matchings whose mismatches sum to at most $B$. There is a cap allocation totaling $B$ covering those mismatches; the sum of local risks is contained in the corresponding summed interval. Taking the minimum of lower endpoints and maximum of upper endpoints over all allocations preserves containment. Conversely, a feasible split has at least one local matching in each component, so their union is globally feasible. With exact frontiers, each extremizing split and its attaining local matchings combine into a global matching attaining the stated endpoint. At zero budget every feasible local cap is zero and Theorem~\ref{thm:minmis} gives exactness.
\end{proof}

\begin{theorem}[Dominance over compatible monolithic relaxation]\label{thm:dom}
For a fixed transcript with a nonempty feasible set, let $\Lambda$ be the multiplier grid of a monolithic relaxation using the same admissible matching space and global cap $B$. Suppose each relaxed component uses a grid containing $\Lambda$, or uses an exact local frontier. Then the composed hybrid interval is contained in the monolithic interval.
\end{theorem}
\begin{proof}
For any feasible allocation $(q_i)$ totaling $B$ and any $\lambda\in\Lambda$,
\begin{equation}
\sum_i\ell_i(q_i)\geq\sum_iD_i(0,\lambda;w_i)-\lambda B.
\end{equation}
By exact matching factorization, the right-hand side equals the monolithic directional relaxation at $\lambda$. Minimization over feasible allocations leaves the inequality unchanged. Maximization over $\Lambda$ yields $L_{\rm hybrid}\geq L_{\rm mono}$; clipping to the population range preserves this ordering. Applying the argument to $-w$ proves $U_{\rm hybrid}\leq U_{\rm mono}$.
\end{proof}
The common-grid condition is important: the implementation uses component-size-dependent penalty values, and the historical monolithic and hybrid benchmark configurations are not identical. Their empirical differences do not isolate the effect of decomposition alone. Nevertheless, Theorem~\ref{thm:dom} identifies a rigorous certificate-tightness advantage in a matched configuration.

\subsection{Example: a relaxation-induced abstention}
Consider four records per source with alarm indicators $(1,0,1,0)$, and a graph containing only the diagonal and cyclically shifted matchings. Their risks are two and four. Suppose $b=1$, $k=3$, and two queried diagonal edges both receive a zero reply. The diagonal matching requires two wrong replies, so only the shifted matching is feasible. The exact risk is four. A Lagrangian relaxation that interpolates between the risk--mismatch pairs $(2,2)$ and $(4,0)$ yields the lower bound three at cap one: even an optimized continuous multiplier cannot exclude that intermediate value. The exact component frontier excludes it, returning $[4,4]$ and a rejection. The monolithic relaxation may instead return $[3,4]$ and abstain. This example distinguishes computational ambiguity from genuine evidence ambiguity; it does not rely on a favorable choice of query policy.

\section{Hybrid single- and multi-step verification}\label{sec:algorithm}
\subsection{Query generation and conservative contraction}
The solver first obtains a reference matching, computes the component partition and caches local frontiers. A candidate query pool draws edges from contrasting local extremal assignments; for small exact components it also includes edges that vary across currently feasible matchings. Candidates are prioritized by local interval width, with cost and round-robin component selection controlling the shortlist. When $b>0$, risk-invariant components may still affect global error allocation; they are not universally excluded. The implementation uses a bounded shortlist, so it is not guaranteed to include every decision-critical query.

For a transcript $T$, denote the current outer interval by $I_T$ and its width by $W(T)$. For a query batch $Q$, compute feasible leaves $T'=T\cup\{(e,y_e):e\in Q\}$. Unaffected component frontiers are reused. Each touched component is recomputed for the candidate replies and combined with the unchanged frontiers. Infeasible leaves are eliminated using exact mismatch feasibility. We can intersect each resulting interval with the parent interval, since $\F_{T'}\subseteq\F_T$. The guaranteed contraction is
\begin{equation}\label{eq:contract}
g_T(Q)=W(T)-\max_{y:\,\F_{T'}\ne\varnothing} W(T').
\end{equation}
For parent-clipped intervals $g_T(Q)\geq0$. Every admissible full response to $Q$ decreases the certified interval width by at least this amount. This measures the change in the outer certificate, not necessarily the reduction of the exact feasible interval. The single-step variant restricts $|Q|=1$.

The selection rule ranks batches lexicographically: (i) whether all feasible leaves are conclusive; (ii) $g_T(Q)/\sum_{e\in Q}c_e$; (iii) the fraction of leaves conclusive; (iv) average contraction per cost; (v) lower cost and deterministic edge order. The average quantities are tie-breakers, not calibrated probabilities. The selected batch is optimal only under this scoring rule within the evaluated shortlist. Its edges are queried in increasing cost order, with early stopping whenever a valid decision is reached. If unresolved, the procedure replans. The historical multi-step experiments use shortlist size five, maximum depth three and the further implementation limit $|Q|\leq b+2$.

\begin{table}[htbp]\centering\small
\caption{CROSS-TRACE hybrid verification pseudocode. The exact fixed-continuation solver in Section~\ref{sec:limits} is a separate reference, not called by this heuristic.}\label{tab:algorithm}
\begin{tabularx}{\linewidth}{@{}rX@{}}\toprule
1 & Input $G,w,c,b,k$ and maximum query count $h$; obtain reference matching and admissible components. \\
2 & Set transcript $T=\varnothing$. Cache local frontiers and compute global interval by \eqref{eq:dp}. \\
3 & If inconsistent or conclusive, return decision and interval. If $|T|=h$, return abstention. \\
4 & Build shortlist $P$ of unqueried edges using local witnesses and variable edges. \\
5 & For each eligible batch $Q\subseteq P$, reuse untouched component frontiers. \\
6 & Enumerate reply strings on $Q$; recompute touched frontiers, exclude infeasible branches, and score using \eqref{eq:contract} and the tie-break rules. \\
7 & Choose the highest-scoring batch; if none is available, abstain. \\
8 & For each selected edge (cheapest first), obtain a reply, append it to $T$, recompute the certificate, and stop at any conclusive decision or query limit. \\
9 & Return to step 3. \\
\bottomrule\end{tabularx}
\end{table}

\subsection{The corruption-budget plateau}
\begin{proposition}[Initial plateau]\label{prop:plateau}
For every transcript of length $t\leq b$, $\F_T=\M(G)$. Consequently, the exact risk interval cannot shrink during the first $b$ distinct-edge queries.
\end{proposition}
\begin{proof}
Every matching has at most $t$ disagreements with $t$ binary replies, so every matching remains feasible when $t\leq b$.
\end{proof}
This simple result exposes a weakness of greedy interval contraction. When the first query cannot change the exact interval, all single-query worst-case contraction scores can be zero. Two or more such queries can nevertheless be informative together.

For example, take two records per source, with alarms $(1,0)$ on both sides, and all four candidate edges. The two possible risks are one and two; set $k=1$, $b=1$. The opposing matchings disagree on all four edges. A single query cannot distinguish them and neither can two queries in the worst case: two Hamming balls of radius one can intersect. Any three distinct queries separate them by Theorem~\ref{thm:separation}. The three-query batch has guaranteed full interval contraction, even though every singleton has zero guaranteed contraction. The implementation reproduced this example by evaluating all feasible leaves. This is a property of the declared error model, not a guarantee that longer lookahead will always choose better verification paths in practice.

\subsection{Complexity}
Once a reference perfect matching is found, the contracted graph and its strongly connected components require $O(n+|E|)$ traversal and storage. Exact local enumeration has factorial worst-case cost in component size; the fixed cutoff limits that expense. A large uncached local frontier needs one mismatch-minimizing assignment plus at most $2|\Lambda_i|$ directional assignments. The code uses dense assignment for components of at most 300 vertices and sparse weighted matching beyond that size. The multiplier set in the positive-budget hybrid implementation is drawn from $\{0,1,2,4,8,16,32,64,128,256,n_i+1\}$ (duplicates removed); zero budget uses $\{0,n_i+1\}$. Early exit is possible when an unconstrained minimizer also minimizes mismatch.

The frontier composition costs $O(sb^2)$ arithmetic operations and can be reused through prefix/suffix arrays and local caching. Single-query evaluation affects one component. With shortlist size $p$ and depth $d$, batch evaluation visits at most $\sum_{j=1}^{d}{p\choose j}2^j$ response leaves, before feasibility pruning. Unchanged-component composition is performed once per batch, followed by at most $d$ additional convolutions per leaf and the necessary local solves. The bounded depth controls the exponential growth but can exclude the only useful sequence of queries, especially when the error budget is large. A single irreducible component offers no factorization benefit. No polynomial bound for optimal query selection or approximation ratio to the exact adaptive optimum is claimed.

\section{Experimental design}\label{sec:experiments}

\subsection{Reference methods}
The explicit small-instance baseline enumerates every feasible perfect matching. Random selection and cheapest-first provide basic controls; witness selection uses contrasting local assignments without evaluating all possible replies. Single-step contraction and multi-step contraction use the hybrid certificate and different planning horizons. For small exact graphs, we also implement two probabilistic policies on the same feasible-set decision model.

For EC$^2$ \cite{golovin}, an atomic hypothesis is $(x,M)$, where $x\in\M(G)$ and $M\subseteq E$ is a full reply-error mask with $|M|\leq b$. Each atom receives equal prior weight and yields deterministic binary outcomes. The number of compatible atoms for matching $x$, after a transcript leaving $r$ unqueried edges, is
\begin{equation}
N_T(x)=\begin{cases}\displaystyle\sum_{j=0}^{\min(r,b-m_T(x))}{r\choose j}, &m_T(x)\leq b,\\0,&\text{otherwise}.\end{cases}
\end{equation}
Let $A_T,B_T$ denote the total compatible atom counts in the two risk classes. For reply $y$ to query $e$, use the corresponding counts $A_y,B_y$, with $p_y=(A_y+B_y)/(A_T+B_T)$. The cost-normalized expected EC$^2$ cut is proportional to $(A_TB_T-\sum_y p_y A_yB_y)/c_e$. Bayesian entropy uses the expected reduction of binary class entropy instead. Both query policies stop only when the remaining feasible matchings have a common risk class; the prior never acts as a substitute for evidence. This is an independent implementation of the published EC$^2$ objective under the expanded finite prior, not a reproduction of the authors' original datasets or code. These methods enumerate hypotheses and are used only on small graphs.

An exact adaptive minimax decision tree is a further reference, with $V(T)=0$ for a resolved transcript and otherwise
\begin{equation}
V(T)=\min_{e\notin S}\big[c_e+\max_{y:\F_{T\cup(e,y)}\ne\varnothing}V(T\cup(e,y))\big].
\end{equation}
An unresolved terminal state has infinite cost. The implementation memoizes the queried-edge mask and capped mismatch counts for enumerated matchings. This objective is worst-case cost, whereas measured realized costs describe selected response paths; those quantities must not be conflated.

\subsection{Synthetic graph protocols}
For the external-policy comparison, candidate graphs are constructed from the identity, a cyclic shift and additional seeded random permutations. Alarm flags are drawn with probability 0.25, query costs are integers from one to nine, and the threshold is the floor of the initial interval midpoint. Among seeds 0--39, 17 graphs with four or five records per source have initially ambiguous risk. A true matching is sampled from the feasible matching space. Each graph is evaluated under seven schedules: truthful replies for $b=0$; truthful or one flipped reply (at index 0 or 3) for $b=1$; truthful or two flips (indices 0 and 2, or 1 and 4) for $b=2$. All seven methods have an eight-query limit. A separate three-record benchmark compares multi-step, single-step, EC$^2$ and minimax on eight matched cases, with the full edge count as the limit.

The large-graph benchmark uses 100, 500, 1,000 and 10,000 records per side. Connected candidate graphs contain identity, cyclic shift and random-permutation edges. Modular graphs contain complete four-record blocks and inter-block edges that do not occur in a perfect matching. Four blocks contain nontrivial union-risk uncertainty; the rest have invariant risk. This deliberately tests the decomposition mechanism rather than simulating an enterprise workload. Limits are 3 or 6 queries on connected graphs and 12 on modular graphs; $b\in\{0,1\}$, with the first delivered reply flipped for $b=1$. There are 12 scenarios per graph family and four methods per scenario. The legacy monolithic witness policy differs from hybrid methods in both bound computation and query generation, so it is not a pure timing ablation.

\subsection{Industrial telemetry replay}
The HIL-based augmented ICS (HAI) dataset \cite{hai} provides synchronized physical testbed measurements. We use two archived files containing 54,000 measurement rows and matching timestamp labels. The exact upstream release corresponding to these local filenames was not independently established; the supplemental manifest preserves their hashes. After verifying timestamp uniqueness and agreement, the first 10,800 rows are reserved chronologically for calibration (10,206 labeled benign). The remaining 43,200 rows include 40,813 benign and 2,387 attack-labeled rows.

Two anomaly monitors use separate physical sensor groups: P1 (26 nonconstant channels) and P2--P4 (24 channels). Each monitor computes the mean absolute deviation from the benign calibration median, divided per channel by its calibration standard deviation. Its threshold is the benign calibration score's 95th percentile. These simple monitors create an interpretable alarm stream; we do not present them as state-of-the-art attack detectors. Their held-out benign alarm rates are 36.63\% and 25.96\%, respectively.

Twelve evenly spaced, nonoverlapping 200-row held-out windows are selected before considering the audit results. Filtering to known benign rows leaves 2,153 distinct timestamps. The original timestamp identifies the true pairing. To introduce controlled correspondence uncertainty, the second view is permuted and its timestamps shifted by random integer offsets within $\pm2$ or $\pm10$ seconds. A candidate edge is included when the observed timestamps differ by no more than that radius, ensuring true-edge coverage by construction. A fixed 10\% limit is considered first with the earlier relaxed solver. The more difficult hybrid experiments use a limit at the initial risk midpoint; this is a deliberately chosen stress threshold rather than a production policy. Costs are one, $b=0$ or $1$, with the first delivered reply flipped when $b=1$. The hybrid eight-query experiment includes 48 scenarios per method; an exploratory 32-query run focuses on the 28 initially ambiguous scenarios. The multi-step HAI extension was interrupted after ten complete scenarios per method and is reported separately.

\subsection{Live two-endpoint TCP testbed}
The laboratory test uses actual benign loopback TCP transactions, with separate client and server processes writing endpoint records. A length-prefixed request is sent and the server returns its SHA-256 payload digest. Workload size and legitimate service delay vary. A unique ephemeral client socket port and agreement of both recorded payload digests establish the one-to-one correspondence; all 160 pairs pass these checks. Eight batches of five transactions (40 records) calibrate a latency alarm on the client and a size alarm on the server at their respective 75th percentiles. The remaining 24 batches (120 transactions) form the held-out population. All workloads are benign. Held-out individual alarm rates are 25.00\% and 39.17\%; the true union rate across the 120 transactions is 54.17\%.

For each five-transaction batch, hide the port and digest identifiers, randomly permute server records, and use a complete within-batch candidate graph. The fixed risk cap is 40\% ($k=2$), with unit query costs and a 12-query cap. Four schedules are evaluated: $b=0$ truthful; $b=1$ truthful; $b=1$ with the second reply flipped; and $b=2$ with the first and fourth replies flipped. The 96 matched scenarios per method contain 40 that straddle the threshold at the empty transcript. The other 56 are resolved without any queries. A nonzero initial interval width alone is not evidence of decision ambiguity; some such intervals lie wholly above or below the risk cap. This distinction is used in the analysis below.

This test records real communications and independently generated endpoint logs, but it is a researcher-controlled laboratory workload, not a production network or two independently deployed security products. Both benign truth and correspondence are known in the testbed. The candidate uncertainty, adversarial reply corruption and verification costs are imposed in the replay.

\section{Results}\label{sec:results}
\subsection{Correctness and certificate behavior}
The hybrid test suite records 768 transcript comparisons against exhaustive enumeration, including 275 feasible exact-mode comparisons, 274 feasible relaxed-mode comparisons, and 25 cases where relaxed bounds are strictly conservative. A further 96 adaptive simulations found no incorrect conclusive decisions. The batch suite checks 768 hypothetical three-query leaves against exhaustive feasible matchings, including infeasible branches, and reproduces the two-matching plateau example. All recorded assertions pass. These are small-instance software checks; the mathematical guarantees rely on the stated model and correctly solved optimization subproblems, not on the number of successful tests.

\subsection{Query-policy comparison}
Table~\ref{tab:small} reports all seven small synthetic methods. Single-step contraction resolves 112 of 119 cases; multi-step and EC$^2$ each resolve 111. Multi-step incurs an average cost of 13.97 compared with 13.42 for single-step and 13.73 for EC$^2$. The improvement over random is substantial in this controlled family, but the more informative comparisons show that deeper lookahead is not automatically advantageous. Average costs include audits that stop unresolved at the cap. A lower incurred cost is not the cost of guaranteed successful certification.
\begin{table}[htbp]\centering\small
\caption{Small connected synthetic graphs: 119 matched scenarios per method. Costs include abstentions; lower cost is not a substitute for higher resolution. No wrong conclusive decisions.}\label{tab:small}
\begin{tabular}{@{}lrrrr@{}}\toprule
Method & Resolved & Rate (\%) & Mean cost & Mean queries\\\midrule
Single-step contraction &112&94.12&13.42&4.84\\
Multi-step contraction &111&93.28&13.97&4.80\\
EC$^2$ &111&93.28&13.73&4.96\\
Hybrid witness &108&90.76&14.05&5.26\\
Bayesian entropy &106&89.08&15.49&4.26\\
Cheapest-first &104&87.39&14.51&5.41\\
Random &99&83.19&27.18&5.57\\\bottomrule
\end{tabular}
\end{table}
A cluster bootstrap of 4,000 replicates, resampling the 17 graphs with equal weight and retaining each graph's dependent corruption scenarios, gives an exploratory multi-step-minus-single-step resolution difference of $-0.84$ percentage points (percentile interval $[-3.36,1.68]$). Against EC$^2$ the difference is zero ($[-4.20,4.20]$); against entropy it is $+4.20$ ($[1.68,7.56]$). These intervals describe variation across the constructed graph family and are not confirmatory population-level claims. We do not apply multiple-comparison significance language to the results.

In the eight tiny minimax cases all four methods resolve every scenario. Mean realized costs are 6.13 for multi-step, 6.75 for EC$^2$, 7.50 for single-step and 8.63 for the minimax policy. The latter optimizes maximum admissible continuation cost; its larger average realized cost on these paths does not mean the heuristic beats the minimax optimum. Measuring a worst-case optimality gap on a larger collection of complete decision trees remains future work.

\subsection{Live testbed: probabilistic prioritization is useful}
\begin{figure}[htbp]\centering
\includegraphics[width=.98\linewidth]{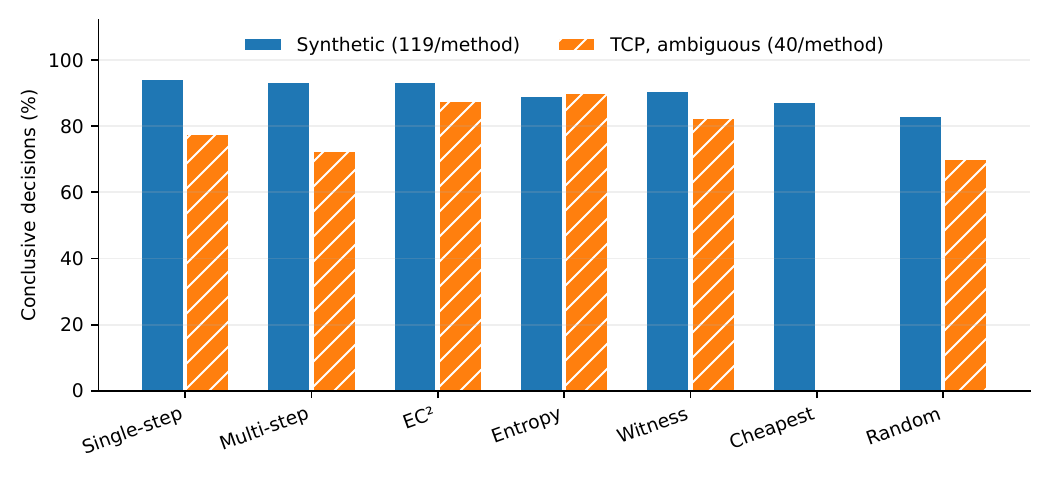}
\caption{Resolution rates on 119 matched synthetic scenarios and 40 genuinely decision-ambiguous live laboratory scenarios per method. Cheapest-first was not run in the live comparison. The figure is generated from the saved per-scenario CSVs.}\label{fig:resolution}
\end{figure}

Table~\ref{tab:live} reports only the 40 genuinely ambiguous scenarios per method. EC$^2$ and Bayesian entropy resolve 35 and 36, respectively; multi-step resolves 29. Since the unit costs equal the number of checks, these two reference policies also have lower mean incurred verification cost. Over all 96 scenarios, multi-step resolves 85 and entropy 92, including the 56 trivial-at-start cases in each total. Figure~\ref{fig:resolution} displays the synthetic and live active subsets side by side. The effect of the query strategy depends on graph structure, costs and response patterns. The result supports using a probabilistic policy as an efficient selector when a usable prior exists, while retaining the independent deterministic certificate for stopping.
\begin{table}[htbp]\centering\small
\caption{Live laboratory TCP replay: 40 initially decision-ambiguous scenarios per method (10 held-out batches under four error schedules). All conclusive decisions correct. Unit query costs.}\label{tab:live}
\begin{tabular}{@{}lrrr@{}}\toprule
Method & Resolved & Rate (\%) & Mean cost\\\midrule
Bayesian entropy &36&90.0&6.35\\
EC$^2$ &35&87.5&6.65\\
Hybrid witness &33&82.5&8.40\\
Single-step contraction &31&77.5&8.68\\
Multi-step contraction &29&72.5&9.00\\
Random &28&70.0&9.55\\\bottomrule
\end{tabular}
\end{table}

\subsection{Industrial replay: few hard decisions resolve}
The initial 10\% HAI threshold is too easy to assess active verification: the earlier sparse relaxed solver classifies all 96 runs (16 certify, 80 reject) before any query. At the midpoint stress thresholds, 28 of the 48 configurations per method are genuinely ambiguous. At an eight-query cap, hybrid contraction and hybrid witness each resolve two, while legacy witness and random resolve none. Increasing the cap to 32 resolves five with hybrid contraction and four with hybrid witness. The other 23 and 24 cases, respectively, abstain. Table~\ref{tab:hai} reports these outcomes. This improvement is small, and the extended budget was chosen after the initial experiment; it is exploratory. The partial multi-step run contains ten matched ambiguous cases per method, none resolved at eight queries, and cannot support a complete multi-step comparison on HAI.
\begin{table}[htbp]\centering\small
\caption{HAI decision-boundary replay: resolved initially ambiguous cases out of 28 per method. No wrong conclusive decisions. The 32-query run repeats the ambiguous cases and is exploratory.}\label{tab:hai}
\begin{tabular}{@{}lrrr@{}}\toprule
Method & 8 queries & 32 queries & Mean cost at 32\\\midrule
Hybrid contraction &2&5&28.61\\
Hybrid witness &2&4&29.25\\
Legacy monolithic witness &0&0&32.00\\
Hybrid random &0&0&32.00\\\bottomrule
\end{tabular}
\end{table}
The replay shows why a successful detector calibration is not assumed: the held-out source alarm rates have shifted substantially. It also shows that risk certification alone cannot make weak correspondence evidence informative. The known benign labels are used offline to form the evaluation population; the audit is not estimating labels under attack.

\subsection{General graph scalability and structure dependence}
In 12 modular scenarios, hybrid contraction resolves six, hybrid witness four, and legacy witness four; random resolves none. Mean incurred costs are 14.92, 16.08, 22.83 and 66.17, respectively. In all 12 connected scenarios, every tested method abstains within its short query budget. Thus the largest-graph timings assess computing and updating bounds, not reliable large-scale decision completion.

\begin{figure}[htbp]\centering
\includegraphics[width=.96\linewidth]{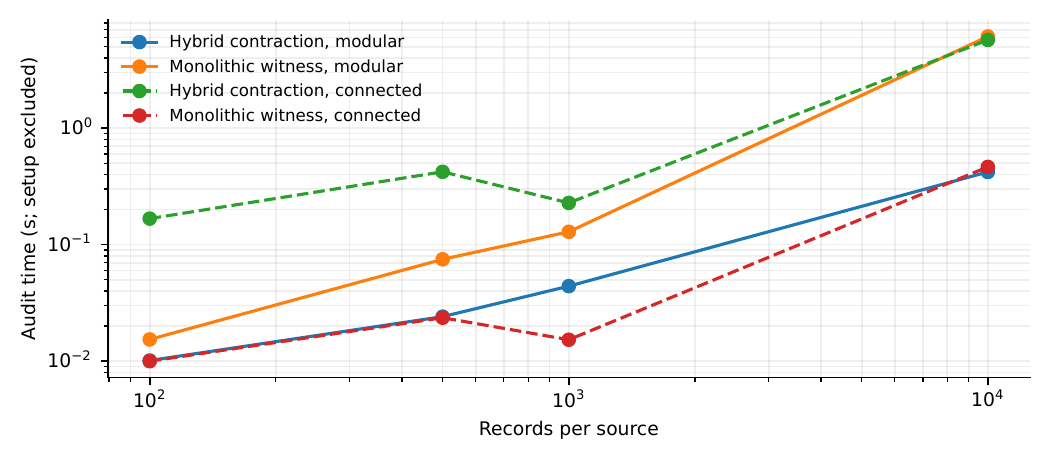}
\caption{Representative seed-zero audit times ($b=1$) on modular and irreducible graphs. Hybrid setup is excluded. Query limits differ by graph family and size; all connected scenarios abstain. The modular graph deliberately exposes small independent matching components.}\label{fig:runtime}
\end{figure}

At 10,000 records per source with $b=1$, the modular instance has 42,499 edges and 2,500 admissible components of four records each. Hybrid contraction takes 0.420 s for the audit, plus 0.432 s of hybrid setup, compared with 6.118 s for the legacy witness audit. On the irreducible connected instance (39,996 edges), hybrid contraction instead takes 5.713 s plus 0.082 s of setup; legacy witness takes 0.465 s. All these audits abstain. Figure~\ref{fig:runtime} shows representative seed-zero timings over graph sizes. Setup timing is not consistently isolated across implementations; legacy audit time includes construction of its own sparse solver, whereas hybrid setup is separately measured. These wall-clock observations are exploratory and not a universal speedup claim.
The historical monolithic sparse benchmark additionally processes connected graphs of up to 79,967 edges at target degree eight. All 84 budget-limited runs abstain; these demonstrate computation of bounds on larger graphs, not decision resolution. The multi-step planner is not benchmarked at this scale. It would be misleading to transfer that scalability number to multi-step verification or to claim that the additional lookahead reduces runtime.

\section{Discussion}\label{sec:discussion}
The results distinguish two kinds of success. First, the evidence model can make a conclusive answer logically justified. The shared-budget frontiers preserve the global uncertainty constraint, and the exact--relaxed architecture provides a way of tightening the certificate where matching structure allows it. The residual-distance criterion also establishes when no verification ordering can guarantee resolution. Second, a planner must obtain useful evidence at an acceptable cost. The empirical comparison does not identify a universally best policy. The exact guarantees in Sections~\ref{sec:limits}--\ref{sec:frontiers} apply independently of the planner; this is the most useful aspect of the separation between evidence and decisions.

The live comparison provides a particularly clear counterweight to a simplistic novelty narrative. Multi-step lookahead can provably escape a zero-contraction singleton plateau in a constructed example. Yet on the observed laboratory transactions, EC$^2$ and Bayesian entropy are more efficient in the measured scenarios. A worst-case batch objective can spend queries protecting against responses that do not occur on the realized path. Conversely, a prior-driven strategy could perform poorly under a different response distribution. A prior is therefore useful for scheduling, but it should not determine when a security decision is declared valid. A plausible future extension is to switch between a scalable probabilistic priority model and a residual-separation lookahead only when evidence indicates that a plateau is blocking progress. We have not implemented or evaluated that switching algorithm.

Theorem~\ref{thm:dom} and the relaxation example give a different kind of contribution: a certificate can become strictly tighter by retaining integral local risk frontiers, without changing the true correspondence or verifying another edge. The gain is most pronounced when small independent matching components exist. If most uncertainty is contained in one irreducible component, repeated local branch evaluation can cost more than monolithic witness selection. A practical deployment would need to measure the cost of obtaining an additional link check relative to solver computation, rather than assuming that all verification is expensive.

\subsection{Implications for critical infrastructure protection}
Industrial operators often maintain multiple sources of security observations, including process historians, network monitors and application logs. Before an alarm rule is introduced or revised, a bounded false-alarm audit on an agreed benign reference window can help determine whether its combined alarm burden meets a locally chosen criterion. CROSS-TRACE would use a candidate linkage graph derived from documented time and identity constraints; ambiguous correspondences would be checked against a trusted evidence service, and the operator would receive a certificate or an explicit abstention. This is a proposed use case, not an evaluated plant deployment. An infrastructure operator must independently establish candidate-graph coverage, the benign reference population, the meaning of alarm indicators, and the defensible reply-error budget. These requirements are especially important when clocks are unreliable or process and network observations have different granularity. Certification of a union false-alarm rate alone neither establishes attack detection performance nor justifies automated process-control changes. Availability, incident response, safety constraints and operator workload require separate assessment.

\subsection{Threats to validity and scope}
\textit{Model assumptions.} The candidate graph must contain the true perfect matching, the two source populations must be complete and one-to-one, benign labels and alarm indicators must be correct, and the global reply-error bound must hold. Missing records, many-to-one aggregation, corrupted labels, unknown corruption budgets and exclusion of true candidate edges are outside the guarantee. Inconsistency cannot detect every failure of these conditions. Attack labels from HAI are used only to select an offline benign population; they are not inferred by the algorithm. The result is a finite-population statement about the union alarm rule, not a forward generalization bound for a future stream.

\textit{Experimental selection.} The small synthetic study deliberately selects ambiguous graphs and evaluates dependent schedules on each. The modular family is designed to favor the decomposition question. HAI midpoint thresholds create difficult instances and the 32-query extension is exploratory. The actual corruption schedules do not constitute an exhaustive empirical adversary. The partial HAI multi-step run is incomplete. Neither average cost nor resolution rate alone captures total operational utility, and comparison under identical hard monetary budgets remains to be studied. The prior-based baselines are explicit small-instance adaptations and do not establish performance of scalable EC$^2$ implementations. Runtime is measured on the research environment and not on a SOC platform.

\textit{External validity.} HAI is a recorded synchronized industrial testbed, not a pair of independently deployed IDSs. The TCP workload is genuine communication between separate processes on one machine, not independently collected production logs. Neither test estimates actual analyst error rates or verification costs. Third-party co-observed datasets, including LANL unified host and network telemetry \cite{lanl} and corrected OpTC \cite{optc}, were identified but not acquired in the execution environment. Even their common time span and attack labels would not automatically provide verified benign event correspondence. No field validation is claimed. The supplemental adapter requires independently adjudicated unique event identifiers, paired source exports and agreed benign labels. Future work must establish the linkage contract before interpreting a field risk certificate.

\section{Conclusion}
Uncertain event identity creates uncertainty in combined security risk even when each detector's alarms are known. CROSS-TRACE treats link verification as evidence for an aggregate decision, not as a requirement to reconstruct every match. Its exact and relaxed component frontiers preserve a shared bounded-error constraint; their composition gives sound certificates, with sharpness in exact mode and a conditional dominance guarantee over monolithic relaxation. Residual-error separation describes when robust verification is possible, while the corruption-budget plateau explains why one-step contraction can fail to identify informative query combinations. The empirical work confirms these mechanisms on controlled instances and recorded telemetry, but also shows that multi-step lookahead is not consistently the best query policy. The main result is a separation of what can be certified from how evidence is acquired. Further progress requires independent operational ground truth, stronger large-graph query selection, and validation of the assumptions that make the certificate meaningful.

\section*{Data and code availability}
The accompanying reproducibility archive includes source code, formal proof notes, raw synthetic and laboratory result tables, the two endpoint JSONL logs, linkage checks, and the data provenance manifest. The raw HAI files are not redistributed; the archive records their SHA-256 digests and provides replay instructions. Earlier CROSS-TRACE Zenodo deposits (\url{https://doi.org/10.5281/zenodo.24373163} and \url{https://doi.org/10.5281/zenodo.24373347}) concern the predecessor research, not this revised matching-frontier implementation. The current archive has not yet been assigned a new DOI.
\section*{Declarations}
\textbf{Funding:} This research received no funding.\\
\textbf{Competing interests:} The authors declare no competing interests.\\
\textbf{Ethics:} The reported experiments use historical benchmark telemetry and a researcher-controlled benign TCP workload; no human participants were recruited.\\
\textbf{Author contributions:} Halil Ibrahim Dursunoglu:Conceptualization, Methodology, Software, Formal analysis, Investigation, Validation, Data curation, Visualization, Writing – review, Project administration. Kaan Sulkalar: Validation, Writing – original draft, Writing – review and editing.
\section*{Declaration of generative AI and AI-assisted technologies in the manuscript preparation process}
The authors used ChatGPT to assist with language revision and manuscript preparation. The authors take full responsibility for the final article.

\end{document}